\documentclass[conference]{IEEEtran}
\IEEEoverridecommandlockouts

\usepackage{cite}
\usepackage{amsmath,amssymb,amsfonts}
\usepackage{graphicx, color}

\begin{document}

\bstctlcite{IEEEexample:BSTcontrol}

\title{BER-Driven Power and RIS Element Allocation for Secure Two-User Transmission with Artificial Noise}

\author{
\IEEEauthorblockN{
Mustafa Furkan Beker\textsuperscript{1,3},
Ahmet Muaz Aktas\textsuperscript{1,3},
Sefa Kayraklik\textsuperscript{1},
Sultangali Arzykulov\textsuperscript{2},\\
Mehmet Nuri Akinci\textsuperscript{3},
and Ali Gorcin\textsuperscript{1,3}
}

\IEEEauthorblockA{
\textsuperscript{1}
Communications and Signal Processing Research (HISAR) Lab.,
TUBITAK BILGEM, Kocaeli, T\"urkiye
}

\IEEEauthorblockA{
\textsuperscript{2}
Department of Electrical and Computer Engineering,
School of Engineering and Digital Sciences,\\
Nazarbayev University, Astana, Kazakhstan
}

\IEEEauthorblockA{
\textsuperscript{3}
Department of Electronics and Communication Engineering,
Istanbul Technical University, Istanbul, T\"urkiye
}

\IEEEauthorblockA{
\{mustafa.beker, muaz.aktas, sefa.kayraklik\}@tubitak.gov.tr,\\
sultangali.arzykulov@nu.edu.kz,
\{akincime, aligorcin\}@itu.edu.tr
}
}

\maketitle

\begin{abstract}
Reconfigurable intelligent surfaces (RISs) and artificial noise (AN) are promising tools for securing multiuser wireless transmission. However, when AN protects several legitimate users, the reliability of each user depends jointly on the power allocation and on the sharing of the RIS elements. This paper investigates the physical layer security of an RIS-assisted system in which the binary phase-shift keying streams of two legitimate users (Bobs) are carried on the in-phase and quadrature components. A structured quadrature phase-shift keying AN superposed on both streams is canceled by the Bobs, whereas an eavesdropper (Eve) without AN cancellation remains impaired by the AN. A two-stage optimization framework is proposed to minimize the worst-user bit error rate (BER) while keeping the BER at Eve high. The framework first optimizes the power allocation among the AN and the two data streams at a reference RIS configuration, penalizing allocations that reduce the BER at Eve below a security threshold. Then, each binary RIS element is configured sequentially for the user with the currently larger BER, so that the element allocation between the Bobs is not fixed in advance. In this scheme, the BER at Eve approaches 0.5 as the AN power share increases relative to that of the data streams. Simulations and experimental measurements with a software-defined radio testbed and a binary RIS prototype show that the framework substantially improves the reliability of both legitimate users while Eve's reception remains degraded.
\end{abstract}



\section{Introduction}

Due to the broadcast nature of wireless communication, confidential transmissions are inherently vulnerable to passive eavesdropping. Physical layer security (PLS) addresses this vulnerability by exploiting the characteristics of the wireless channel and the signal space to limit the information that unintended receivers can recover. Reconfigurable intelligent surfaces (RISs) have emerged as a promising enabler of PLS because their programmable elements reshape the effective channels of both legitimate users and eavesdroppers~\cite{10736549,10409564,9771335}. After early work that jointly designed the transmit beamforming and the RIS phase shifts to maximize the secrecy rate~\cite{8723525}, RIS-assisted PLS has been studied with artificial noise (AN), learning-based control, and practical implementation constraints~\cite{10736549,10702539}.

AN can impair unintended receivers while minimizing interference with legitimate-user reception~\cite{goel2008guaranteeing} and enhance secrecy in RIS-assisted systems, particularly as the number of eavesdroppers increases~\cite{8972400}. In AN-aided systems, RIS partitioning and power control have also been jointly optimized in closed form~\cite{10066528}. In RIS-assisted networks, a jamming signal has also been designed to arrive as the strongest component at each legitimate user, enabling it to be removed first through successive interference cancellation while leaving the eavesdropper impaired~\cite{wang2022irsnoma}.

RIS-assisted PLS with AN has also been demonstrated experimentally, e.g., through RIS partitioning with AN generated from a pseudo-random seed shared with the legitimate user~\cite{nasser2025acing}. Experimental studies of RIS-assisted AN transmission are nevertheless far fewer than simulation-based ones. In our previous works, an AN-driven RIS-assisted PLS architecture with RIS phase control and power allocation was implemented with software-defined radios (SDRs)~\cite{11593436} and later extended with RIS element allocation~\cite{11637071}. Both works, however, consider a single legitimate user, evaluate the secrecy capacity, and split the RIS between the legitimate user and the eavesdropper. Our two-user RIS-assisted testbed~\cite{ozkan2026noma} demonstrated successive interference cancellation and measured bit error rates (BERs) with a binary RIS, but without AN or an eavesdropper.

With multiple legitimate users, the reliability of each user becomes coupled with the power allocation and the RIS configuration. Accordingly, the transmit beamforming, the AN covariance, and the RIS phase shifts were jointly optimized for a multiuser system with multi-antenna eavesdroppers~\cite{9133130}. Most RIS-assisted PLS studies, however, measure security through information-theoretic quantities such as the secrecy rate or secrecy capacity and rely on continuous or high-resolution RIS optimization~\cite{10736549,10409564}. BER-driven secure multiuser transmission with binary RIS hardware, structured AN cancellation at the legitimate receivers, and adaptive assignment of RIS elements among the users has received little attention, especially in experimental studies.

The main contributions of this paper are threefold. First, we propose a two-user RIS-assisted secure transmission scheme in which two binary phase-shift keying (BPSK) streams occupy the in-phase and quadrature (I/Q) components and structured quadrature phase-shift keying (QPSK) AN is superposed on both components. The legitimate users detect and cancel the AN before data detection, whereas the eavesdropper (Eve) is assumed to recover both streams directly from its I/Q observations. Second, we develop a two-stage BER-driven procedure in which the power allocation is selected based on the worst-user BER under an Eve-side BER penalty. Each RIS element is then optimized sequentially for the user with the larger current BER, so that the element allocation is obtained as an outcome of the optimization. Third, we validate the framework through simulations and experimental measurements with an SDR testbed and a binary RIS prototype, which allows the BER performance to be examined under both modeled and real propagation conditions.


\section{System Model}
\label{sec:system}

\begin{figure}[t]
\centering
\includegraphics[width=0.99\linewidth]{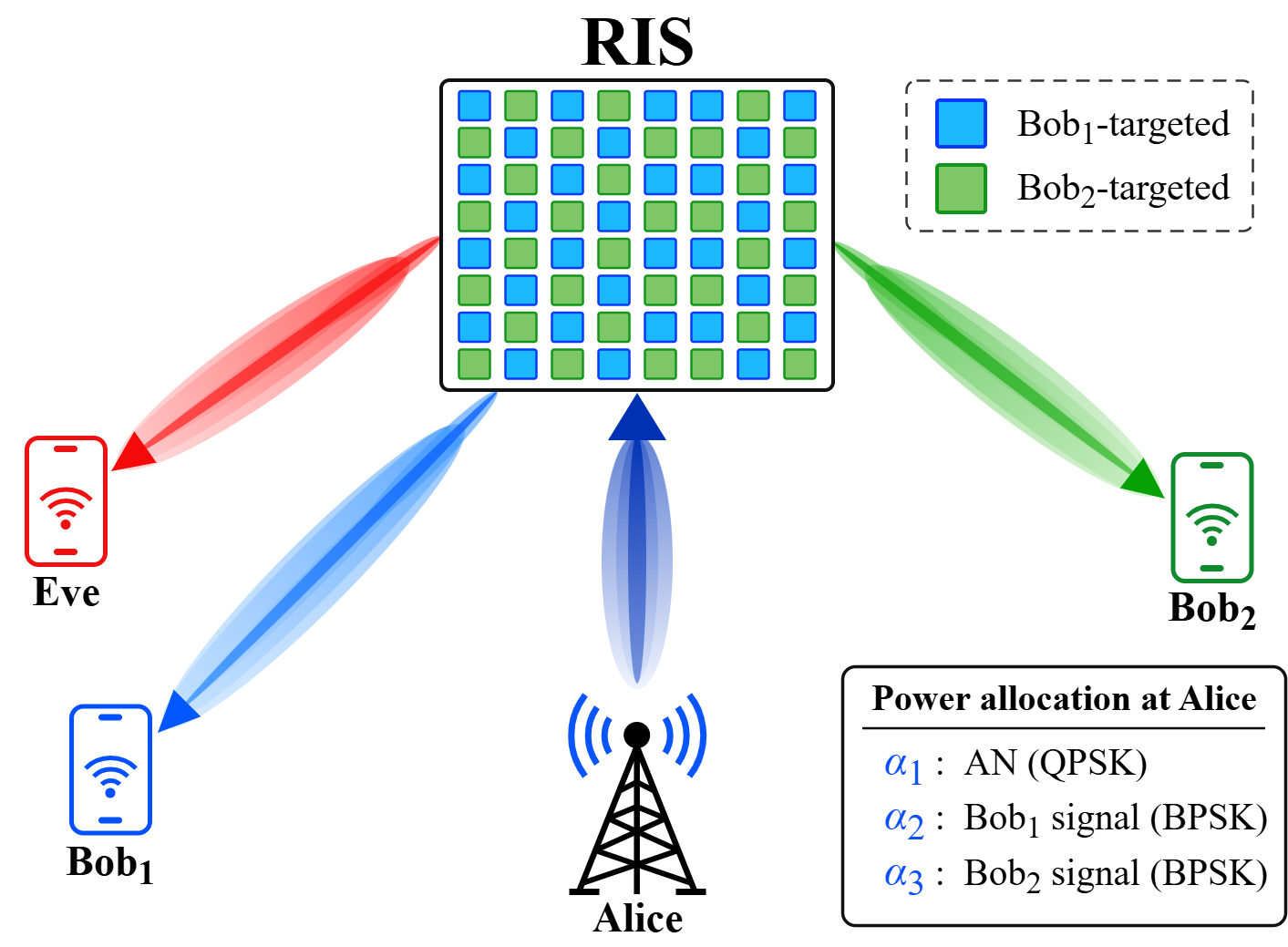}
\caption{RIS-assisted two-user transmission system with Alice, a binary RIS, two legitimate receivers, and a passive eavesdropper.}
\label{fig:system_model} \vspace{-5pt}
\end{figure}

As illustrated in Fig.~\ref{fig:system_model}, an RIS-assisted secure downlink transmission system comprising one transmitter (Alice), two legitimate receivers (Bob$_1$ and Bob$_2$), one passive eavesdropper (Eve), and an $N$-element binary RIS is considered. The direct Alice--receiver links are assumed to be blocked, so that communication is established only through the cascaded Alice--RIS--receiver links.


\subsection{Transmit Signal Model}

Alice simultaneously transmits a structured QPSK AN sequence and two BPSK data streams intended for Bob$_1$ and Bob$_2$. Let $q[m]$ denote the AN symbol and $b_1[m],b_2[m]\in\{-1,+1\}$ the equiprobable BPSK symbols of Bob$_1$ and Bob$_2$ at symbol index $m$, where
\begin{equation}
q[m]=\frac{q_{\mathrm{I}}[m]+jq_{\mathrm{Q}}[m]}{\sqrt{2}},
\quad
q_{\mathrm{I}}[m],q_{\mathrm{Q}}[m]\in\{-1,+1\}.
\label{eq:an_iq}
\end{equation}
The AN is called structured because it is drawn from a finite QPSK alphabet, which is known to the legitimate receivers and enables its detection and cancellation. The AN components $q_{\mathrm{I}}[m]$ and $q_{\mathrm{Q}}[m]$ are independent and equiprobable, and the three symbol sequences are mutually independent, zero-mean, and of unit average power. The transmitted signal is
\begin{equation}
x[m]
=
\sqrt{\alpha_1 P_t}\,q[m]
+
\sqrt{\alpha_2 P_t}\,b_1[m]
+
j\sqrt{\alpha_3 P_t}\,b_2[m],
\label{eq:tx_signal}
\end{equation}
where $P_t$ denotes the total transmit power, and $\alpha_1$, $\alpha_2$, and $\alpha_3$, with $\alpha_1+\alpha_2+\alpha_3=1$ and $\alpha_i\geq0$, denote the power fractions allocated to the AN, Bob$_1$, and Bob$_2$, respectively, so that $\mathbb{E}[|x[m]|^2]=P_t$. These fractions are collected in the power-allocation vector $\boldsymbol{\alpha}=[\alpha_1,\alpha_2,\alpha_3]^{\mathsf T}$. As seen from \eqref{eq:tx_signal}, the streams of Bob$_1$ and Bob$_2$ occupy the in-phase and quadrature components, respectively, whereas the AN spans both components.


\subsection{RIS-Assisted Cascaded Channel Model}

Let $h_{a,n}$ denote the complex channel coefficient between Alice and the $n$th RIS element, and let $h_{n,u}$ denote the channel coefficient between the $n$th RIS element and receiver $u$, where $u\in\{B_1,B_2,E\}$. These coefficients are expressed as
\begin{equation}
h_{a,n}
=
|h_{a,n}|e^{-j\phi_{a,n}},
\qquad
h_{n,u}
=
|h_{n,u}|e^{-j\phi_{n,u}},
\label{eq:channel_coefficients}
\end{equation}
where $|h_{a,n}|$ and $|h_{n,u}|$ denote the corresponding channel amplitudes, while $\phi_{a,n}$ and $\phi_{n,u}$ denote the propagation phases.

Each RIS element applies a binary phase shift $\theta_n\in\{0,\pi\}$, resulting in the reflection coefficient
\begin{equation}
\varphi_n
=
e^{j\theta_n}
\in\{+1,-1\},
\qquad n=1,\ldots,N.
\label{eq:binary_ris}
\end{equation}

For receiver $u\in\{B_1,B_2,E\}$, the cascaded contribution of the $n$th RIS element is defined as
\begin{equation}
c_{n,u}
\triangleq
h_{a,n}h_{n,u},
\qquad
n=1,\ldots,N,
\label{eq:element_cascaded_channel}
\end{equation}
and the effective end-to-end channel observed at receiver
$u$ is
\begin{equation}
g_u(\boldsymbol{\varphi})
=
\sum_{n=1}^{N} c_{n,u}\varphi_n
=
\sum_{n=1}^{N} h_{a,n}h_{n,u}\varphi_n,
\label{eq:cascaded_channel}
\end{equation}
where $\boldsymbol{\varphi}=[\varphi_1,\ldots,\varphi_N]^{\mathsf T}$ denotes the binary RIS reflection vector.

During the sequential RIS optimization in Section~\ref{sec:optimization}, each RIS element is assigned to the legitimate user that is targeted when its binary state is optimized, i.e., the user with the larger BER before that element is optimized. Let $\mathcal{S}_1$ and $\mathcal{S}_2$, with $\mathcal{S}_1\cup\mathcal{S}_2=\{1,\ldots,N\}$ and $\mathcal{S}_1\cap\mathcal{S}_2=\varnothing$, denote the sets of elements assigned to Bob$_1$ and Bob$_2$, respectively, and let $K_1=|\mathcal{S}_1|$ and $K_2=|\mathcal{S}_2|=N-K_1$. The element-allocation ratio is defined as
\begin{equation}
\beta=\frac{K_1}{N},\qquad 0\leq\beta\leq1.
\label{eq:beta_definition}
\end{equation}
Using these allocation sets, the effective channel of receiver $u\in\{B_1,B_2,E\}$ can be decomposed as
\begin{equation}
g_u(\boldsymbol{\varphi})
=
\sum_{n\in\mathcal{S}_1}
c_{n,u}\varphi_n
+
\sum_{n\in\mathcal{S}_2}
c_{n,u}\varphi_n,
\label{eq:allocated_cascaded_channel}
\end{equation}
which shows that assigning an element to a user does not isolate it from the other receivers: an element assigned to either user still contributes to the effective channels of Bob$_1$, Bob$_2$, and Eve.


\subsection{Received Signal Model}

Using the transmitted signal in \eqref{eq:tx_signal} and the effective channel in \eqref{eq:cascaded_channel}, the received signal
at receiver $u\in\{B_1,B_2,E\}$ is expressed as
\begin{equation}
y_u[m]
=
g_u(\boldsymbol{\varphi})x[m]
+
n_u[m],
\label{eq:received_signal}
\end{equation}
where $n_u[m]\sim\mathcal{CN}(0,\sigma_u^2)$ denotes the additive white Gaussian noise (AWGN) at receiver $u$, independent across symbols and receivers.

After the phase of the effective channel is compensated, the received signal can be written as
\begin{equation}
\widetilde{y}_u[m]
=
e^{-j\angle g_u(\boldsymbol{\varphi})}y_u[m]
=
|g_u(\boldsymbol{\varphi})|x[m]
+
\widetilde{n}_u[m],
\label{eq:phase_comp_received}
\end{equation}
where $\widetilde{n}_u[m]$ denotes the phase-rotated AWGN term, which, owing to the circular symmetry of the AWGN, has the same distribution as $n_u[m]$.

At the legitimate receivers, the structured QPSK AN component is detected and reconstructed before the information symbols are detected. At receiver $u\in\{B_1,B_2\}$, the AN symbol is detected by a component-wise QPSK hard decision that treats the user streams as interference,
\begin{equation}
\widehat{q}_u[m]
=
\frac{\operatorname{sgn}\!\left(\Re\{\widetilde{y}_u[m]\}\right)
+j\operatorname{sgn}\!\left(\Im\{\widetilde{y}_u[m]\}\right)}{\sqrt{2}}.
\label{eq:an_detection}
\end{equation}
Assuming that the received AN amplitude $|g_u(\boldsymbol{\varphi})|\sqrt{\alpha_1P_t}$ is known at the legitimate receivers, the reconstructed AN component is then subtracted from the phase-compensated received signal as
\begin{equation}
r_u[m]
=
\widetilde{y}_u[m]
-
|g_u(\boldsymbol{\varphi})|
\sqrt{\alpha_1 P_t}\,
\widehat{q}_u[m],
\label{eq:an_cancellation}
\end{equation}
which yields
\begin{equation}
\begin{aligned}
r_u[m]
&=
|g_u(\boldsymbol{\varphi})|
\Big(
\sqrt{\alpha_2 P_t}\,b_1[m]
+
j\sqrt{\alpha_3 P_t}\,b_2[m]
\Big)
\\
&\quad+
|g_u(\boldsymbol{\varphi})|
\sqrt{\alpha_1 P_t}
\left(q[m]-\widehat{q}_u[m]\right)
+
\widetilde{n}_u[m].
\end{aligned}
\label{eq:post_an_cancellation}
\end{equation}

The decision variables of Bob$_1$ and Bob$_2$ are $z_{B_1}[m]=\Re\{r_{B_1}[m]\}$ and $z_{B_2}[m]=\Im\{r_{B_2}[m]\}$, respectively. When the AN symbol is correctly detected, i.e., $\widehat{q}_u[m]=q[m]$, the AN contribution is completely removed, and the decision variables reduce to
\begin{equation}
\begin{aligned}
z_{B_1}[m;\boldsymbol{\alpha},\boldsymbol{\varphi}]&=|g_{B_1}(\boldsymbol{\varphi})|\sqrt{\alpha_2 P_t}\,b_1[m]+\widetilde{n}_{B_1,\mathrm{I}}[m],\\
z_{B_2}[m;\boldsymbol{\alpha},\boldsymbol{\varphi}]&=|g_{B_2}(\boldsymbol{\varphi})|\sqrt{\alpha_3 P_t}\,b_2[m]+\widetilde{n}_{B_2,\mathrm{Q}}[m],
\end{aligned}
\label{eq:bob_decision_signal}
\end{equation}
where $\widetilde{n}_{u,\mathrm{I}}[m]=\Re\{\widetilde{n}_u[m]\}$ and $\widetilde{n}_{u,\mathrm{Q}}[m]=\Im\{\widetilde{n}_u[m]\}$ denote the in-phase and quadrature noise components. Since phase compensation preserves the AWGN statistics, $\widetilde{n}_{u,\mathrm{I}}[m]$ and $\widetilde{n}_{u,\mathrm{Q}}[m]$ are independent and distributed as $\mathcal{N}(0,\sigma_u^2/2)$.

Eve is assumed to know the phase of its effective channel and to perform symbol-by-symbol detection without AN cancellation. Therefore, its observations for detecting the Bob$_1$ and Bob$_2$ streams are obtained directly from the in-phase and quadrature components of the phase-compensated received signal, respectively, i.e.,
\begin{equation}
\begin{aligned}
&z_{E,1}[m;\boldsymbol{\alpha},\boldsymbol{\varphi}]
=\Re\{\widetilde{y}_E[m]\}
=|g_E(\boldsymbol{\varphi})|\sqrt{\alpha_2P_t}\,b_1[m]\\
&\quad+|g_E(\boldsymbol{\varphi})|\sqrt{\alpha_1P_t/2}\,q_{\mathrm{I}}[m]
+\widetilde{n}_{E,\mathrm{I}}[m],
\end{aligned}
\label{eq:eve_bob1_observation}
\end{equation}
and
\begin{equation}
\begin{aligned}
&z_{E,2}[m;\boldsymbol{\alpha},\boldsymbol{\varphi}]
=\Im\{\widetilde{y}_E[m]\}
=|g_E(\boldsymbol{\varphi})|\sqrt{\alpha_3P_t}\,b_2[m]\\
&\quad+|g_E(\boldsymbol{\varphi})|\sqrt{\alpha_1P_t/2}\,q_{\mathrm{Q}}[m]
+\widetilde{n}_{E,\mathrm{Q}}[m].
\end{aligned}
\label{eq:eve_bob2_observation}
\end{equation}

Hence, the two information-bearing streams occupy orthogonal in-phase and quadrature dimensions and do not interfere with each other under the considered ideal I/Q signal model. The structured AN is canceled only at the legitimate receivers and remains present in the observations of Eve. Bob$_1$ and Bob$_2$ are trusted users, and confidentiality is considered only against Eve. Eve is assumed to be unaware of the AN structure and the power allocation and therefore detects the user streams without accounting for the AN. 


\subsection{Detection and BER Model}

Based on the decision variables $z_{B_k}[m;\boldsymbol{\alpha},\boldsymbol{\varphi}]$, the hard BPSK decisions at the legitimate receivers are given by
\begin{equation}
\widehat{b}_k[m;\boldsymbol{\alpha},\boldsymbol{\varphi}]=\operatorname{sgn}\!\left(z_{B_k}[m;\boldsymbol{\alpha},\boldsymbol{\varphi}]\right),
\quad
k\in\{1,2\}.
\label{eq:detection_B}
\end{equation}

Similarly, Eve attempts to recover the two user streams
from its in-phase and quadrature observations as
\begin{equation}
\widehat{b}_{E,k}[m;\boldsymbol{\alpha},\boldsymbol{\varphi}]=\operatorname{sgn}\!\left(z_{E,k}[m;\boldsymbol{\alpha},\boldsymbol{\varphi}]\right),
\quad
k\in\{1,2\}.
\label{eq:detection_E}
\end{equation}

For a sequence of $N_b$ transmitted bits, the BER of a detected stream is defined as
\begin{equation}
\mathrm{BER}(\boldsymbol{\alpha},\boldsymbol{\varphi})
=
\frac{N_{\mathrm{err}}(\boldsymbol{\alpha},\boldsymbol{\varphi})}{N_b},
\label{eq:ber_definition}
\end{equation}
where $N_{\mathrm{err}}(\boldsymbol{\alpha},\boldsymbol{\varphi})$ is the number of bit errors in the decisions \eqref{eq:detection_B} or \eqref{eq:detection_E}. The resulting BERs of Bob$_k$ and of the Bob$_k$ stream at Eve, which quantify the reliability of the legitimate links and how well Eve recovers the streams, are denoted by $\mathrm{BER}_{B_k}(\boldsymbol{\alpha},\boldsymbol{\varphi})$ and $\mathrm{BER}_{E,k}(\boldsymbol{\alpha},\boldsymbol{\varphi})$, respectively. As $N_b$ grows, \eqref{eq:ber_definition} converges to the error probabilities given below. As in the BER-based security criterion of~\cite{klinc2011ldpc}, a stream is regarded as protected against Eve when its BER at Eve is not lower than a prescribed security threshold $\tau_E$.

For a given RIS configuration $\boldsymbol{\varphi}$, let
\begin{equation}
\gamma_u(\boldsymbol{\varphi})\triangleq\frac{|g_u(\boldsymbol{\varphi})|^2P_t}{\sigma_u^2},
\qquad u\in\{B_1,B_2,E\},
\label{eq:snr}
\end{equation}
denote the received signal-to-noise ratio (SNR), and define $\mu_u\triangleq\sqrt{\alpha_1\gamma_u(\boldsymbol{\varphi})}$ and $\nu_{u,k}\triangleq\sqrt{2\alpha_{k+1}\gamma_u(\boldsymbol{\varphi})}$, $k\in\{1,2\}$, which are the per-component amplitudes of the AN and of the Bob$_k$ stream, normalized by the per-component noise standard deviation $\sigma_u/\sqrt{2}$. Since the in-phase and quadrature components are decoupled, an AN detection error on one component affects only the user stream carried on the same component. Conditioning on the AN and data symbols in \eqref{eq:post_an_cancellation} and on the sign of the AN decision yields the BER of Bob$_k$ after AN cancellation as
\begin{equation}
\begin{aligned}
\mathrm{BER}_{B_k}(\boldsymbol{\alpha},\boldsymbol{\varphi})
&=Q\!\left(\nu\right)
+\tfrac{1}{2}\Big[Q\!\left(\mu-\nu\right)-Q\!\left(\mu+\nu\right)\\
&\qquad+Q\!\left(2\mu+\nu\right)-Q\!\left(2\mu-\nu\right)\Big],
\end{aligned}
\label{eq:ber_bob}
\end{equation}
with $\mu=\mu_{B_k}$ and $\nu=\nu_{B_k,k}$, where $Q(\cdot)$ is the Gaussian $Q$-function. As $\mu\to\infty$, i.e., when the AN detection becomes error-free, \eqref{eq:ber_bob} reduces to the BPSK error probability $Q\big(\sqrt{2\alpha_{k+1}\gamma_{B_k}(\boldsymbol{\varphi})}\big)$. Since Eve detects the user streams directly from \eqref{eq:eve_bob1_observation} and \eqref{eq:eve_bob2_observation}, its BER for the Bob$_k$ stream is
\begin{equation}
\mathrm{BER}_{E,k}(\boldsymbol{\alpha},\boldsymbol{\varphi})
=\tfrac{1}{2}\Big[Q\!\left(\nu_{E,k}+\mu_E\right)+Q\!\left(\nu_{E,k}-\mu_E\right)\Big],
\label{eq:ber_eve}
\end{equation}
which approaches $0.5$ as $\alpha_1$ increases relative to $\alpha_{k+1}$.


\section{BER-Driven Power and RIS Element Optimization}
\label{sec:optimization}

The optimization is performed in two consecutive stages: the power allocation is first determined with the RIS in a fixed reference configuration and is then held constant while the binary RIS states are optimized sequentially.


\subsection{Power Allocation Optimization}

In the first stage, all RIS elements are set to $\theta_n=0$, i.e., $\boldsymbol{\varphi}=\mathbf{1}_N$, which is the reference configuration. Under this configuration, the power fractions assigned to the AN, Bob$_1$, and Bob$_2$ are searched over a discrete grid.

The candidate set of power-allocation vectors is
\begin{equation}
\mathcal{A}
=
\left\{
\boldsymbol{\alpha}:
\alpha_i\in\{0,\Delta_{\alpha},\ldots,1\},\;
\alpha_1+\alpha_2+\alpha_3=1
\right\},
\label{eq:alpha_search_set}
\end{equation}
where $\Delta_{\alpha}$ denotes the step size of the search grid.

For each candidate power allocation, the BERs of Bob$_1$, Bob$_2$, and the two streams observed by Eve are evaluated using the receiver model described in Section~\ref{sec:system}. To promote balanced reliability between the legitimate users, the legitimate-side performance is represented by the worst-user BER,
\begin{equation}
J_{\mathrm{B}}(\boldsymbol{\alpha},\boldsymbol{\varphi})
=
\max
\left\{
\mathrm{BER}_{B_1}(\boldsymbol{\alpha},\boldsymbol{\varphi}),
\mathrm{BER}_{B_2}(\boldsymbol{\alpha},\boldsymbol{\varphi})
\right\}.
\label{eq:worst_user_ber}
\end{equation}

To penalize allocations for which either Eve BER falls below $\tau_E$, an Eve-side penalty is introduced as
\begin{equation}
\mathcal{P}_{E}(\boldsymbol{\alpha},\boldsymbol{\varphi})
=
\lambda_E
\sum_{k=1}^{2}
\left[
\tau_E-\mathrm{BER}_{E,k}(\boldsymbol{\alpha},\boldsymbol{\varphi})
\right]^+,
\label{eq:eve_ber_penalty}
\end{equation}
where $[x]^+\triangleq\max(x,0)$ and $\lambda_E$ controls the penalty strength. The selected power allocation is then obtained as
\begin{equation}
\boldsymbol{\alpha}^{\star}
=
\underset{\boldsymbol{\alpha}\in\mathcal{A}}
{\operatorname{arg\,min}}
\left[
J_{\mathrm{B}}(\boldsymbol{\alpha},\mathbf{1}_N)
+
\mathcal{P}_{E}(\boldsymbol{\alpha},\mathbf{1}_N)
\right],
\label{eq:optimal_power_allocation}
\end{equation}
where both terms are evaluated at the reference configuration $\boldsymbol{\varphi}=\mathbf{1}_N$, since the RIS is kept fixed during this stage. These BERs can be computed from \eqref{eq:ber_bob} and \eqref{eq:ber_eve} with $\gamma_u(\mathbf{1}_N)$ or, as in Section~\ref{sec:results}, estimated by counting bit errors.


\begin{figure}[t]
\centering
\includegraphics[width=0.9\linewidth]{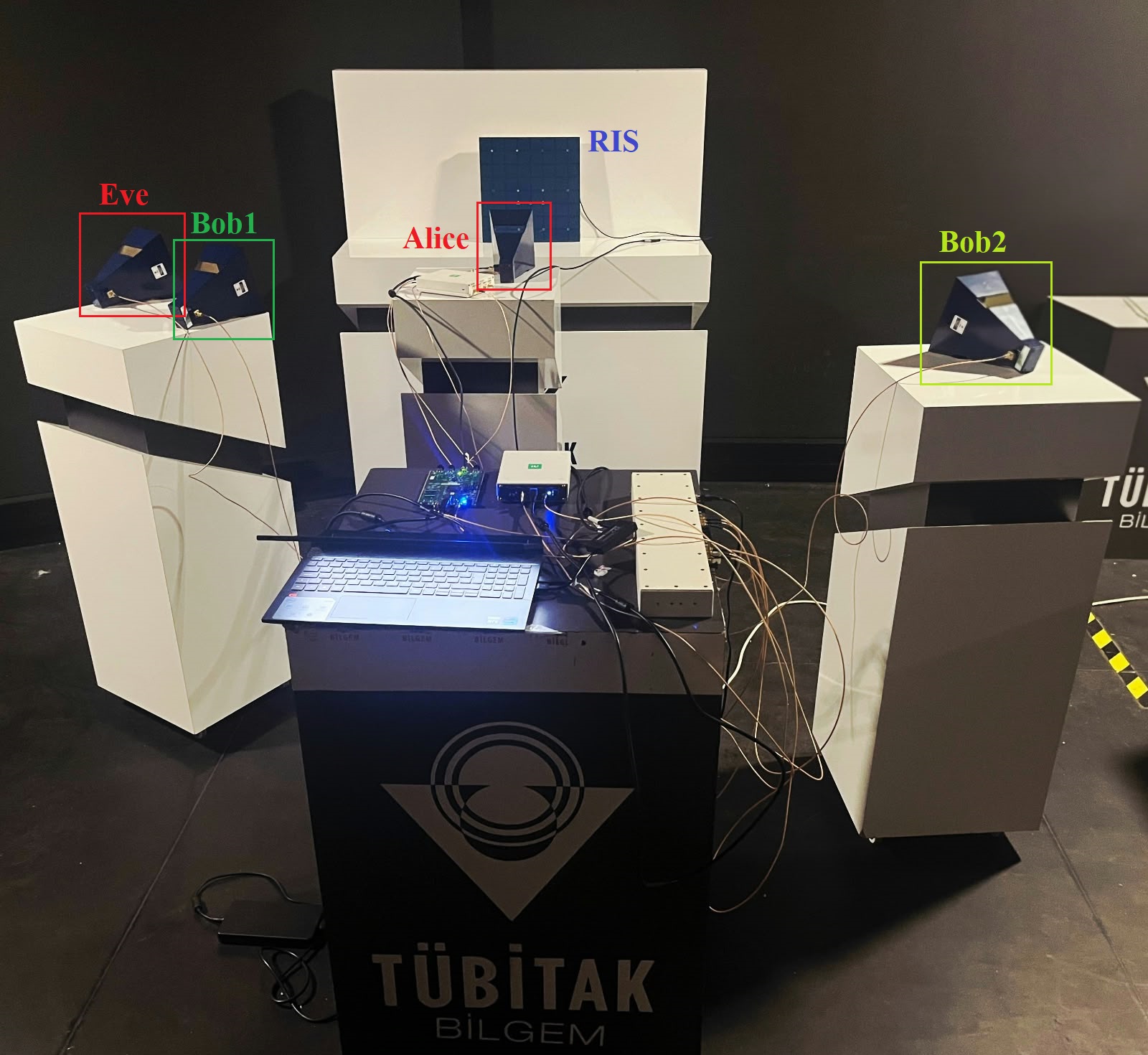}
\caption{Measurement setup and node placement.}
\label{fig:exp_setup}\vspace{-15pt}
\end{figure}

\subsection{Sequential RIS Element Allocation and Binary Phase Optimization}

After $\boldsymbol{\alpha}^{\star}$ is obtained, the power allocation is fixed and the sequential optimization is initialized at the reference configuration $\boldsymbol{\varphi}=\mathbf{1}_N$. As in the greedy binary configuration of~\cite{pei2021ris,11593436}, the RIS elements are then processed sequentially in a fixed order. At each iteration, the BERs of both users are first evaluated with the currently accepted RIS configuration, and the user with the larger BER, Bob$_{k_n^{\star}}$, is selected as the target user,
\begin{equation}
k_n^{\star}
=
\underset{k\in\{1,2\}}
{\operatorname{arg\,max}}\;
\mathrm{BER}_{B_k}\big(\boldsymbol{\alpha}^{\star},\boldsymbol{\varphi}^{(n-1)}\big),
\label{eq:target_user}
\end{equation}
where $\boldsymbol{\varphi}^{(n-1)}$ denotes the RIS configuration accepted after the first $n-1$ iterations, with $\boldsymbol{\varphi}^{(0)}=\mathbf{1}_N$.

For the $n$th element, the two binary phase shifts $\theta_n\in\{0,\pi\}$, i.e., $\varphi_n\in\{+1,-1\}$, are evaluated while all previously accepted RIS states are retained. The state producing the lower BER for the selected target user is accepted,
\begin{equation}
\theta_n^{\star}
=
\underset{\theta_n\in\{0,\pi\}}
{\operatorname{arg\,min}}\;
\mathrm{BER}_{B_{k_n^{\star}}}\big(\boldsymbol{\alpha}^{\star},\boldsymbol{\varphi}\big),
\label{eq:binary_ris_update}
\end{equation}
where $\boldsymbol{\varphi}$ is obtained from $\boldsymbol{\varphi}^{(n-1)}$ by setting its $n$th entry to $e^{j\theta_n}$, and $\boldsymbol{\varphi}^{(n)}$ is the configuration obtained with $\theta_n=\theta_n^{\star}$.

The same procedure is repeated until all $N$ RIS elements have been processed. The user selected at each iteration determines whether the corresponding element belongs to $\mathcal{S}_1$ or $\mathcal{S}_2$, as defined in Section~\ref{sec:system}. Consequently, the resulting $K_1$, $K_2$, and element-allocation ratio $\beta=K_1/N$ are outcomes of the sequential BER-driven optimization rather than quantities fixed in advance.

The binary-state decision is made solely according to the BER of the target user at the current iteration. The worst-user BER $J_{\mathrm{B}}(\boldsymbol{\alpha}^{\star},\boldsymbol{\varphi})$ is retained as an overall reliability indicator, whereas the Eve BERs are monitored during the RIS search but do not directly enter the element-wise state selection. 


\section{Simulation and Experimental Results}
\label{sec:results}


\subsection{Simulation Results}
\label{subsec:sim_results}

The simulations consider an $8\times8$ RIS ($N=64$) with an element spacing of $4.1$~cm at $3.75$~GHz under free-space propagation, where the transmit antenna ($13$~dBi) and the RIS elements are modeled as cosine antenna elements. The transmit and noise powers are $P_t=-13$~dBm and $\sigma_u^2=-80$~dBm, and Alice, the RIS, Bob$_1$, Bob$_2$, and Eve are located at $(0.70,0,0.35)$, $(0,0,0.42)$, $(1.15,-0.60,0.35)$, $(1.50,0.80,0.35)$, and $(0.95,-0.90,0.35)$~m, respectively, which approximate the measurement geometry in Fig.~\ref{fig:exp_setup}. As in the experiment, the BER of each stream is estimated over $2\times10^5$ bits for each power-allocation candidate and over $4\times10^5$ bits for each RIS state, with the same random bits and noise samples used for all candidates.

\begin{figure}[t]
\centering
\includegraphics[width=0.99\linewidth]{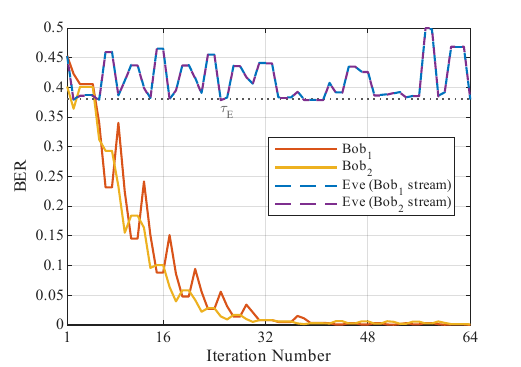}
\caption{Simulated BERs during the sequential RIS optimization; the dotted line marks $\tau_E$.}
\label{fig:ber_iteration_sim}\vspace{-5pt}
\end{figure}

With $\Delta_{\alpha}=0.01$, $\tau_E=0.38$, and $\lambda_E=100$, the power-allocation search yields $\boldsymbol{\alpha}^{\star}=(0.80,0.10,0.10)$, i.e., most of the transmit power is assigned to the AN. At $\boldsymbol{\alpha}^{\star}$, the BERs of Bob$_1$ and Bob$_2$ are $0.419$ and $0.436$, and both Eve BERs are approximately $0.38$. As the RIS elements are processed, the worst-user BER in Fig.~\ref{fig:ber_iteration_sim} decreases from $0.453$ at the first update and remains below $0.05$ from the $26$th and below $10^{-2}$ from the $39$th update onward. The final BERs of Bob$_1$ and Bob$_2$ are $2.4\times10^{-4}$ and $1.1\times10^{-3}$, respectively, and their SNRs increase to $18.2$ and $17.1$~dB. The target user alternates between Bob$_1$ and Bob$_2$ throughout the optimization, resulting in $K_1=34$ and $K_2=30$, i.e., $\beta\approx0.53$. Since $\alpha_2^{\star}=\alpha_3^{\star}$, the Eve BERs of the two streams differ by less than $0.002$. They vary between approximately $0.38$ and $0.50$ during the optimization. Since they do not enter the state selection, they fall marginally below $\tau_E$ in some updates.


\subsection{Experimental Results}
\label{subsec:exp_results}

\begin{figure}[t]
\centering
\includegraphics[width=0.99\linewidth]{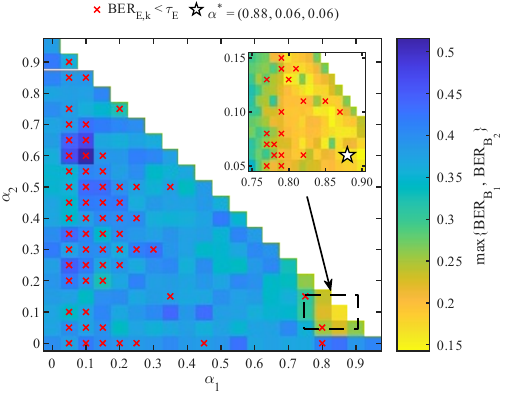}
\caption{Measured worst-user BER over the coarse power-allocation grid (yellow indicates low BER), with the fine grid in the inset. Crosses mark allocations with an Eve BER below $\tau_E$; the star marks $\boldsymbol{\alpha}^{\star}$.}
\label{fig:alpha_grid_exp}\vspace{-10pt}
\end{figure}

The measurement setup in Fig.~\ref{fig:exp_setup} consists of three synchronized Universal Software Radio Peripheral (USRP) B210 SDRs operating at $3.75$~GHz and an $8\times8$ ($N=64$) binary RIS prototype~\cite{yerliRIS}. One radio acts as Alice, the two receive channels of the second radio serve as Bob$_1$ and Bob$_2$, and the third radio acts as Eve. Bob$_1$ and Bob$_2$ thus share a local oscillator. The radios run at $500$~kS/s with two samples per symbol, and each frame contains a $1024$-symbol QPSK preamble and a $4000$-symbol payload. The radios share a common $10$-MHz clock and a one-pulse-per-second reference distributed by an OctoClock. In the experiment, $\tau_E=0.3$ and $\lambda_E=100$ are used, and the BER of each stream is evaluated over $2\times10^5$ bits for each power-allocation candidate and over $4\times10^5$ bits for each RIS state. The power allocation is first searched with a step size of $0.05$, which yields $(0.85,0.10,0.05)$, and then refined with $\Delta_\alpha=0.01$ over $\alpha_1\in[0.75,0.90]$ and $\alpha_2\in[0.05,0.15]$, which yields $\boldsymbol{\alpha}^{\star}=(0.88,0.06,0.06)$. In the reference RIS configuration, the measured Bob$_1$ and Bob$_2$ BERs at $\boldsymbol{\alpha}^{\star}$ are $0.143$ and $0.123$, while both Eve BERs are approximately $0.39$. At least one Eve BER falls below $\tau_E$ in $62$ coarse-grid and $18$ fine-grid candidates, as marked in Fig.~\ref{fig:alpha_grid_exp}. These allocations are excluded by the penalty term, and the lowest worst-user BER among the penalized fine-grid candidates, $0.153$, is already higher than the $0.143$ at $\boldsymbol{\alpha}^{\star}$.

\begin{figure}[t]
\centering
\includegraphics[width=0.95\linewidth]{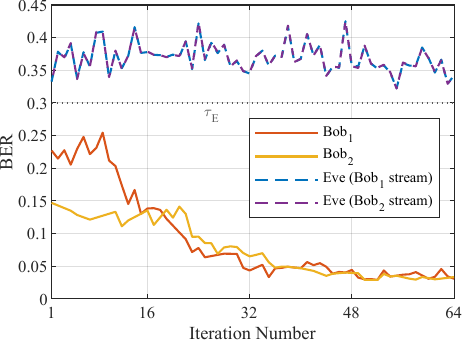}
\caption{Measured BERs during the sequential RIS optimization; the dotted line marks $\tau_E$.}
\label{fig:ber_iteration_exp}\vspace{-10pt}
\end{figure}

\begin{figure}[t]
\centering
\includegraphics[width=0.99\linewidth]{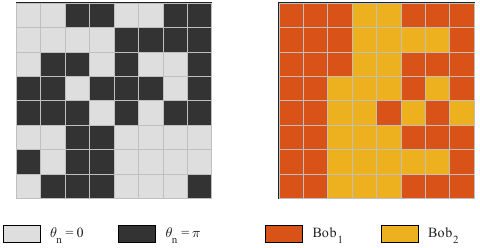}
\caption{Final RIS configuration in the experiment: phase states (left) and target users (right).}
\label{fig:ris_map_exp}\vspace{-5pt}
\end{figure}

Fig.~\ref{fig:ber_iteration_exp} shows the BERs measured during the sequential RIS optimization. The fluctuations of the individual curves, particularly during the first updates, reflect measurement variations and the fact that a state that improves the target user may degrade the reception of the other user. As the elements are optimized, the BERs of Bob$_1$ and Bob$_2$ decrease from $0.227$ and $0.147$ at the first update to $0.031$ and $0.033$ after all $64$ updates, respectively. Accordingly, the worst-user BER is reduced by approximately $85\%$ and remains below $0.06$ from the $35$th update onward. Bob$_1$ is the target user in $K_1=37$ updates and Bob$_2$ in $K_2=27$ updates, i.e., $\beta\approx0.58$. Since the elements are processed column by column, the target-user map in Fig.~\ref{fig:ris_map_exp} also reflects the progress of the optimization: Bob$_1$ is targeted throughout the first two columns, i.e., during the first $16$ updates, Bob$_2$ in most of the third to fifth columns, and the target alternates in the last three columns. Hence, the elements assigned to each user do not form the fixed partition used in~\cite{11593436}. As in the simulation, the Eve BERs of the two streams differ by less than $0.003$ since $\alpha_2^{\star}=\alpha_3^{\star}$. They vary between $0.32$ and $0.43$ during the optimization and end at $0.342$, remaining above $\tau_E$ throughout.

\begin{figure}[!t]
\centering
\includegraphics[width=0.99\linewidth]{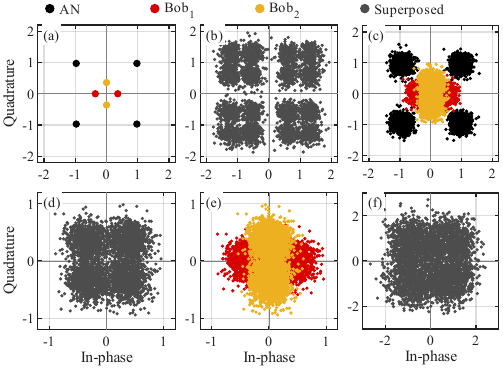}
\caption{Constellations with the final RIS configuration (one $4000$-symbol payload): (a) ideal transmitted components for $\boldsymbol{\alpha}^{\star}$; Bob$_1$ (b) received, (c) separated using its decisions, (d) after AN cancellation, and (e) user components after AN cancellation; (f) Eve, received.}
\label{fig:constellation_exp}\vspace{-10pt}
\end{figure}

The measured constellations in Fig.~\ref{fig:constellation_exp} illustrate the processing at Bob$_1$ with the final RIS configuration. The received signal in Fig.~\ref{fig:constellation_exp}(b) exhibits the 16-point structure of the transmitted superposition in Fig.~\ref{fig:constellation_exp}(a). Separating this signal into its AN and data components with the decisions of Bob$_1$, as in Fig.~\ref{fig:constellation_exp}(c), shows that the AN forms the dominant outer QPSK clusters. After the AN is detected and canceled as in \eqref{eq:an_detection} and \eqref{eq:an_cancellation}, the four-point constellation of the two BPSK streams is recovered in Fig.~\ref{fig:constellation_exp}(d), with the Bob$_1$ and Bob$_2$ streams on the in-phase and quadrature components, respectively, as shown in Fig.~\ref{fig:constellation_exp}(e). The constellations at Bob$_2$ behave similarly and are omitted. In contrast, the signal received at Eve in Fig.~\ref{fig:constellation_exp}(f) exhibits no distinguishable constellation structure.


\subsection{Comparison of Simulation and Experimental Results}
\label{subsec:comparison}

The simulation and measurement results agree qualitatively in several respects. In both cases, the AN receives the dominant share of the transmit power, with $\alpha_1^{\star}=0.80$ in the simulation and $\alpha_1^{\star}=0.88$ in the experiment. Bob$_1$ is targeted slightly more often in both cases, with $\beta\approx0.53$ in the simulation and $\beta\approx0.58$ in the experiment, and the BERs of the two users decrease jointly, which reflects the balancing effect of the target-user selection. Moreover, the Eve BERs remain close to or above the respective thresholds in both cases. The main difference lies in the absolute BER values: the measured worst-user BER starts from $0.227$ instead of approximately $0.45$ and saturates at approximately $0.03$, whereas the simulated worst-user BER decreases to approximately $10^{-3}$. The different starting points are attributed to the gain settings and the indoor propagation environment, which are not captured by the free-space model, whereas the residual BER in the experiment is attributed to hardware impairments.

\section{Conclusion}

This paper presented a BER-driven secure transmission scheme for two legitimate users, in which two BPSK streams are multiplexed on the in-phase and quadrature components and protected by structured QPSK AN that is canceled only at the legitimate receivers. The power allocation was selected under an Eve-side BER penalty, and the binary RIS elements were then optimized one by one for the user with the larger BER. In this way, the allocation of the RIS elements between the users is determined by the optimization instead of being fixed beforehand. The simulations and measurements showed consistent behavior, and both yielded AN-dominant power allocations. In the measurements, the RIS optimization reduced the worst-user BER by approximately $85\%$, from $0.227$ at the first update to $0.033$, while the BERs at Eve stayed above the security threshold. The security of the scheme relies on Eve being unaware of the AN structure. Future work will therefore consider eavesdroppers capable of AN cancellation, scenarios with more users and eavesdroppers, and the joint iterative optimization of the power allocation and the RIS configuration.


\bibliographystyle{IEEEtran}
\bibliography{references}

\end{document}